\documentclass[letterpaper,10pt,conference]{ieeeconf} 
\usepackage{verbatim}
\usepackage{amsmath}
\usepackage{amssymb}
\usepackage{graphicx}
\usepackage{microtype}
\usepackage{color}

\IEEEoverridecommandlockouts  
\newtheorem{assumption}{Assumption}
\newtheorem{lem}{Lemma}
\newtheorem{prop}{Proposition}
\newtheorem{thm}{Theorem}

\newtheorem{rem}{\protect\remarkname}

\providecommand{\remarkname}{Remark}

\begin{document}
\title{On Orbital Stability of a Neuromorphic Controlled Pendulum}

\author{
\authorblockN{
Dongjun Wu\authorrefmark{1},
Alessandro Cecconi\authorrefmark{1}\authorrefmark{2}
}
\authorblockA{
\authorrefmark{1}
		KU Leuven, Leuven, Belgium \hspace{3mm}
\authorrefmark{2}
        University of Bologna, Bologna, Italy
}
}

\maketitle
\begin{abstract}
Neuromorphic control provides an alternative approach to embodied
intelligence. The lack of systematic analysis and synthesis tools
is the key challenge posed to control theorists. In this paper, we
provide a rigorous local orbital stability analysis of a closed-loop 
neuromorphic controlled pendulum system under a relatively small set of
assumptions. We provide
necessary and sufficient conditions for local orbital exponential stability,
and point out that, even for such a simple system, stability analysis
seems to be a non-trivial task. This difficulty invites a critical
reassessment of both the analytical tools available to control theorists
and the neuromorphic architectures we choose to build.
\end{abstract}

\section{Introduction}\label{sec:intro}

Neuromorphic control has emerged as a new paradigm for control systems
design based on brain-inspired sensing and computation. It builds
upon neuromorphic engineering, introduced by Mead as a way to reproduce
principles of neural information processing using electronical devices
\cite{mead1990neuromorphic}. The field has since expanded from analog
neural circuits to event-based sensors, spiking processors, and neural
architectures for embodied intelligence \cite{bartolozzi2022embodied,sandamirskaya2022neuromorphic}.
In neuromorphic systems, continuous neural dynamics generate \emph{spikes}
as discrete events, whose \emph{timing} carries the essential information
\cite{ermentrout2010mathematical,sepulchre2022spiking,izhikevich2006dynamical}.
Neural networks can use these event-based signals to implement feedback
control laws that transform sensory information into motor commands.
Numerous applications of neuromorphic control can be found in the
literature, including early developments on neuron servos \cite{deweerth1991simple}
and adaptive neural networks for position and force control \cite{fukuda1992neuromorphic};
 more recent applications include control of robotic arms \cite{dewolf2016spiking,DeWolf_2023,polykretis2023bioinspired}
and drones \cite{paredesvalles2024fully,stroobants2025attitude}.

Yet, there is no consensus on a general set of architectural principles
and systematic design methods for neuromorphic control. One direction,
developed by Sepulchre, Franci, and collaborators, places the intrinsic
dynamics of single neurons and synapses at the center of designing
neuromophic control systems \cite{ribar2021neuromorphic,medvedeva2025formalizing,castanos2017implementing}.
In this approach, notions such as excitability \cite{sepulchre2018excitable},
threshold \cite{sepulchre2025threshold}, mixed positive and negative
feedback \cite{ribar2021neuromorphic}, rebound property \cite{huo2026architecture},
and neuromodulation \cite{sepulchre2019control} now play the central
designing specifications in neuromorphic control. 

Unlike traditional hybrid control \cite{HybridSystem2012}, whose
architectures are built around prescribed switching logic, spiking
neuromorphic control emphasizes designing the continuous neural dynamics
that physically generate and regulate events. The resulting coupling
between neural excitability, event timing, and plant dynamics presents
a demanding analysis and synthesis problem that existing hybrid systems
theory alone does not resolve.    Due to this difficulty, existing
analysis results are often based on substantial simplifications of
the systems. For example, point set practical stability has been studied
by Petri \emph{et al.} in the context of linear time invariant systems
\cite{petri2024analysis,2026PetriTAC}, and by Eilers \emph{et al.}~\cite{eilers2025stability}
for affine nonlinear systems. These results provide practical stabilization
guarantees for models with \emph{impulsive} actuation. 

Compared to point set stabilization, rhythmic control provides an
arguably better test bed for neuromorphic design. Central pattern
generators (CPGs) are bio-inspired circuits capable of generating
rhythmic motor output without requiring rhythmic sensory input. Biological
CPGs are widely found in animal behaviors, and have inspired locomotion
controllers in robotics~\cite{ijspeert2008central}. A standard minimal
CPG motif is the half-center oscillator (HCO), formed by two reciprocally
inhibitory neurons \cite{marder2022new}. The pendulum controller
of Schmetterling \emph{et al.}~\cite{schmetterling2024neuromorphic}
uses coupled HCOs as an artificial CPG to generate finite motor bursts.
In this design, event-based sensory feedback advances or delays the
neural rhythm to coordinate motor actuations with the mechanical motion.
Simulations demonstrate convergence to a high-energy $2{:}1$ rhythm,
though the paper does not address rigorously the stability of the
coupled system. 

Building on the rhythmic pendulum architecture in \cite{schmetterling2024neuromorphic},
Medvedeva \emph{et al.}~\cite{medvedeva2025formalizing} suggested
a general structure for neuromorphic control systems,  and they demonstrated
by the pendulum example that a reduced model yields stability and
ultimate-error bounds and supports robust parameter tuning. Its guarantees
concern the reduced adaptation dynamics, rather than orbital stability
of the full nonlinear motion. Petri \emph{et al.}~\cite{petri2025rhythmic}
use hybrid systems methods to prove existence, uniqueness, and uniform
exponential stability of a limit cycle for a linearized pendulum with
ideal Dirac delta actuations. In that model, impulses are applied
directly at mechanical zero crossings, without an HCO phase state;
extensions to the nonlinear plant are investigated numerically. Medvedeva
and Castaños \cite{medvedeva2025poincare} also reported Poincaré-map
conditions for the existence, uniqueness, and local asymptotic stability
of pendulum limit cycles.

The present paper tackles the stability of the closed rhythmic control
loop introduced in \cite{schmetterling2024neuromorphic} under a small
set of assumptions. In particular, our model incorporates HCO phase
dynamics and sensory phase responses, allowing the analysis to capture
how sensory-induced phase shifts alter subsequent motor timing and
interact with the nonlinear mechanical motion. We analyze local exponential
stability of a $2{:}1$ entrained rotation, with two positive
pendulum rotations and one motor pulse per controller cycle. We retain
the original nonlinear mechanical dynamics and finite-duration motor
actuation. The analysis assumes fixed motor-pulse duration and synchronized
IN-PHASE HCOs. Finite sensory responses are represented by phase-response
curves, and the sensory feedback is assumed to shift the next motor-onset
time while leaving the phase attained at that crossing unchanged to
\emph{first order}.

The \textbf{contribution} of this paper is the following:

We identify \emph{energy variation} and \emph{relative timing} at a fixed sensory event
as two sufficient coordinates to construct 
transverse dynamics around the periodic orbit. Then, we derive a necessary
and sufficient criterion for local orbital exponential orbital stability,
together with a scalar sufficient condition expressed through bounds
on rotational velocity, potential force, and phase-response slopes.
A numerical example illustrates evaluation of the stability conditions.

\section{Modeling of the closed-loop system} \label{sec:model}

In this section, we derive a mathematical model for the closed-loop
system introduced in \cite{schmetterling2024neuromorphic}, namely,
Fig. 4 of \cite{schmetterling2024neuromorphic}.
The system is composed
by four parts: 
\begin{enumerate}
\item the pendulum, which is the controlled plant;
\item a sensor that detects the event when the pendulum crosses a given
position;
\item a pair of half-center-oscillators (HCOs), 
\item a motor which generates torques to control the pendulum. 
\end{enumerate}
An illustrative figure of the closed-loop system is shown in Fig. \ref{fig:cl-blk}
below.

\begin{figure}[h]
\begin{centering}
\includegraphics[scale=0.5]{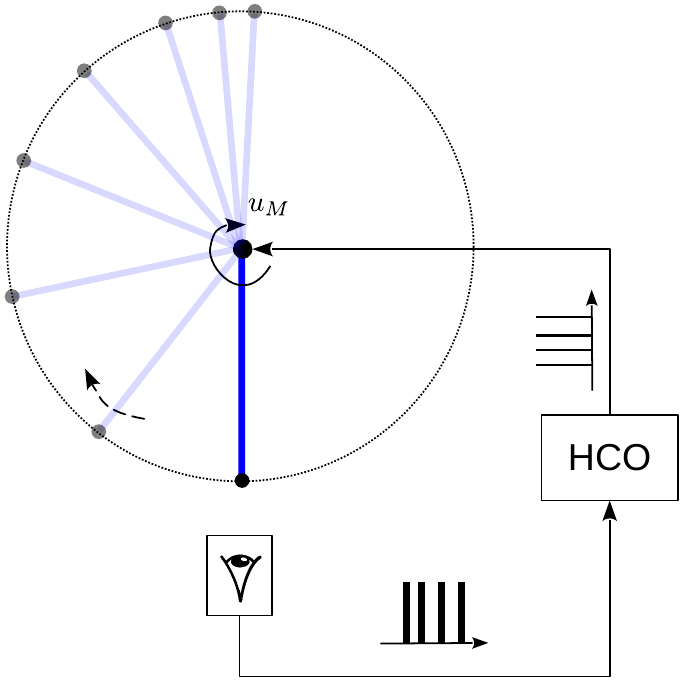}
\par\end{centering}
\caption{The block diagram of the neuromorphic controlled pendulum.}
\label{fig:cl-blk}
\end{figure}

The pendulum is modeled as a one degree-of-freedom mechanical system
\begin{equation}
M\ddot{q}+D\dot{q}+V'(q)=u_{M},\label{eq:common-plant}
\end{equation}
where $M,D$ are positive constants and $V$ is a $C^{2}$ non-negative
potential function. The input $u_{M}$ is a sequence of short motor
pulses with fixed intensity $U>0$ and duration $d>0$. If the $k$th
motor pulse starts at $s_{k}$, then $u_{M}$ can be written as 
\begin{equation}
u_{M}(t)=U\sum_{k}\mathbf{1}_{[s_{k},s_{k}+d)}(t).\label{eq:motor}
\end{equation}

An HCO is consisted by a pair of neurons interconnected by inhibitory
synapses. In \cite{schmetterling2024neuromorphic}, two pairs of such
HCO are used to control the pendulum. The two pairs can work either
in the ANTI-PHASE or IN-PHASE modes. In this paper, we focus on the
IN-PHASE control, 
in which case we may assume that the phases of the two pairs of HCOs
are synchronized. For this reason, it is sufficient to keep only one
pair of HCO and the two neurons of the HCO are labeled as neuron $A$ and neuron $B$.

The timing of the motor events is regulated by the following mechanism.
Whenever the pendulum crosses $q=0\pmod{2\pi}$ (in \cite{schmetterling2024neuromorphic}, the crossing is at
$q= -1$, we can nevertheless assume the crossing is at $q=0$ by adding a shift $+1$) with positive velocity
$\dot{q}>0$, it will generate an event, termed as a \emph{positive
crossing} throughout the paper. Successive positive crossings are
labeled alternately $B$ and $A$, corresponding to sending events
to neuron $B$ and $A$ respectively of the HCO. The events will modify
the phase of the HCO through a \emph{phase-response-curve} mechanisms. As
long as the membrane voltage of neuron $A$ reaches a rising threshold
$v_{{\rm th}}$, the motor starts to actuate. The motor does not actuate at a neuron $B$ spike.
This timing corresponds
to the actuator timing $s_{k}$ in \eqref{eq:motor}.  We have thus
the following event order
\begin{equation}
M_{{\rm off}}\longrightarrow S_{B}\longrightarrow S_{A}\longrightarrow M_{{\rm on}}\to M_{{\rm off}},\label{eq:event-order}
\end{equation}
where $M_{{\rm on}},M_{{\rm off}}$ denote the onset and termination
of the motor pulses respectively, and $S_{B},S_{A}$ denote the two
sensory stimuli. When the event order \eqref{eq:event-order} is exactly periodic,
we call the system achieves a \emph{$2{:}1$ entrainment}.

We model the HCO at the behavioral level, retaining only the information
required for the closed-loop timing analysis. Let $\theta\in S^{1}$
denote its phase and let $\omega_{H}>0$ be its free angular frequency.
Between sensory stimuli, 
\begin{equation}
\dot{\theta}=\omega_{H}.\label{eq:HCO-free}
\end{equation}
For $\sigma\in\{A,B\}$, let 
\begin{equation}
\Delta_{\sigma}:\mathbb{R}\to\mathbb{R}\label{eq:finite-prc}
\end{equation}
be a $C^{1}$, $2\pi$-periodic phase-response curve (PRC)
for the fixed sensory pulse used on channel $\sigma$. That is, if
the pulse arrives at phase $\vartheta$, then $\Delta_{\sigma}(\vartheta)$
is the net phase shift relative to free evolution. Define 
\begin{equation}
H_{\sigma}(\vartheta):=\vartheta+\Delta_{\sigma}(\vartheta),\quad\sigma\in\{A,B\}.\label{eq:Hsigma}
\end{equation}
Under our sign convention, $\Delta_{\sigma}>0$ advances later HCO
events and $\Delta_{\sigma}<0$ delays them. If an experimentally
reported PRC is instead expressed as a time shift $\delta t_{\sigma}$,
with positive $\delta t_{\sigma}$ denoting a delay, then $\Delta_{\sigma}=-\omega_{H}\delta t_{\sigma}$.
Thus the function $\Delta_{\sigma}$ is precisely the phase-shift
curves measured by applying the fixed sensory pulse at different phases
of the HCO. 

We assume that the sensory pulse lasts for a fixed duration $w>0$.
Thus if the phase of HCO is $\vartheta$ when a sensory event arrives,
then at the end of the sensory event, the phase of the HCO is $H_{\sigma}(\vartheta)+\omega_{H}w$. 

Given an existing $2{:}1$ entrained rotation with the prescribed
event order, we seek conditions for its local exponential orbital
stability. The analysis must account for perturbations of both the
pendulum state and the HCO phase, making explicit how mechanical dynamics,
finite motor pulses, and sensory phase responses jointly determine
stability. 

\section{Transverse coordinate }\label{sec:stab}

We adopt the following assumption throughout the paper. Note that
instead of proving the existence of a periodic orbit, we assume there
\emph{is} one. 

\begin{assumption} \label{ass:nonlinear-orbit} 
	Let $q$, $\theta$ denote the pendulum position and HCO phase as
	in Section \ref{sec:model}. We assume there is a periodic
rotation $\Gamma_{*}$ of period $T$ such that 
\begin{equation}\label{eq:nominal-periodicity}
\begin{aligned}
q_{*}(t+T) & =q_{*}(t)+4\pi, & \dot{q}_{*}(t) & >0,\nonumber \\
\theta_{*}(t+T) & =\theta_{*}(t)+2\pi, & s^{*}_{k+1} & =s^{*}_{k}+T.
\end{aligned}
\end{equation}
One cycle has the strict event order \eqref{eq:event-order}. For
each cycle, $s^{*}_{k}+d<t^{*}_{B,k}$, $t^{*}_{B,k}+w<t^{*}_{A,k}$,
and $t^{*}_{A,k}+w<s^{*}_{k+1}$. There are no further sensory or
motor events, and no motor event occurs during a sensory response.
The voltage onset is transverse, $\dot{v}^{*}_{A}(s^{*}_{k})>0$.
These ordering margins persist under the small perturbations considered
below. \end{assumption}

We call $\Gamma_{*}$ the \emph{nominal orbit}. Define the motor-onset phase
by 
\begin{equation}
\theta^{*}_{M}:=\theta_{*}(s^{*}_{0})\pmod{2\pi},\quad\theta^{*}_{M,k}=\theta^{*}_{M}+2\pi k,\label{eq:nominal-motor-phase}
\end{equation}
Note that the value $\theta^{*}_{M}$ is calibrated from the nominal voltage
crossing and is not assigned afresh to a perturbed trajectory.

\begin{figure}[h]
\centering
\includegraphics[scale=0.6]{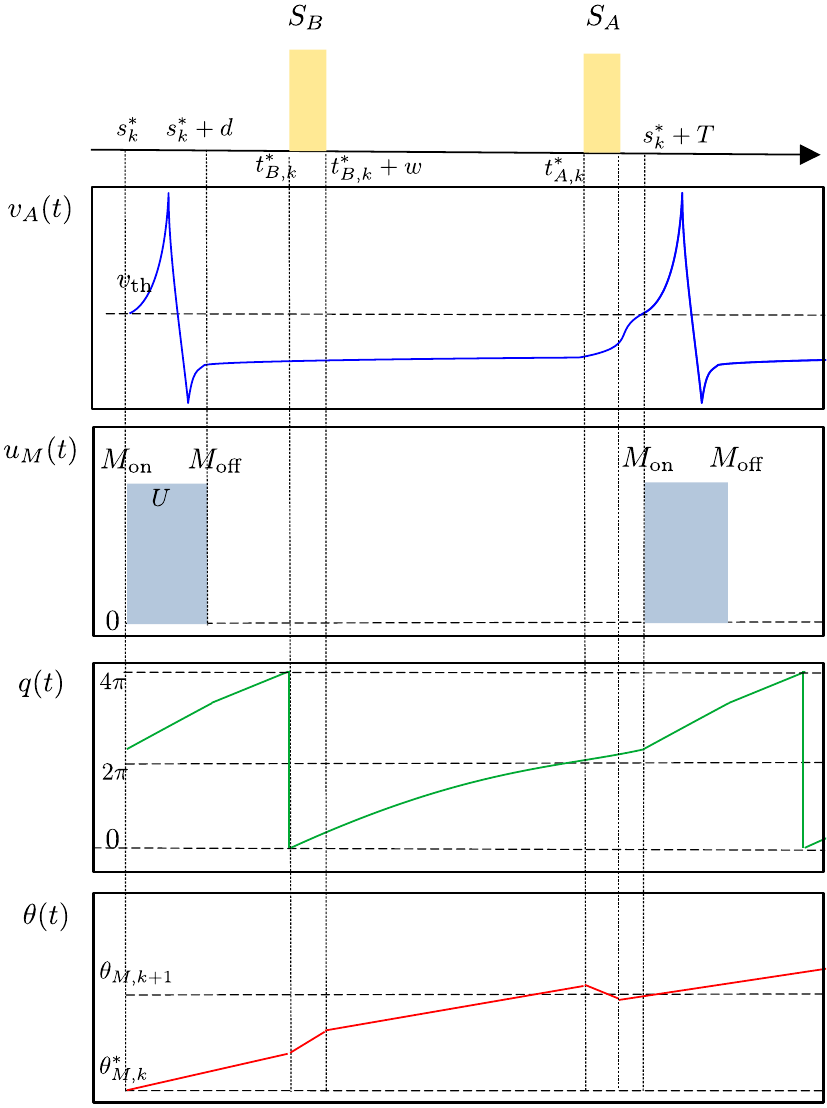}

\caption{Timing of the nominal periodic orbit. From the top to the bottom:
the time axis and the sensory events; $v_{A}(t)$ the membrane voltage
of neuron $A$; $u_{M}(t)$ the motor actuation pulse; $q(t)$ the
pendulum position, with state resetting at $4\pi$; $\theta(t)$ the
phase of the HCO. }\label{fig:timing}
\end{figure}

Fig. \ref{fig:timing} shows some of the key signals associated with the nominal
orbit.

\subsection{Linearization along the orbit}

Let 
\[
X^{*}(t)=(q^{*}(t),\nu^{*}(t),\theta^{*}(t))
\]
denote the nominal periodic orbit, where $\dot{q}=\nu$. Choose the
time origin at a nominal $B$ sensory crossing $q^{*}(0)=0$, $\nu^{*}(0)>0$.

Take the initial data immediately before the $B$ sensory response, or equivalently, at the $B^-$ section.
Consider a differentiable family of perturbed initial conditions,
\begin{align*}
q_{\epsilon}(0) & =0,\quad\nu_{\epsilon}(0)=\nu^{*}_{B}+\epsilon a,\quad\theta_{\epsilon}(0^{-})=\theta^{*}_{B}+\epsilon b,
\end{align*}
where $\nu_B^*$, $\theta_B^*$ are the nominal velocity and HCO phase respectively, and
$a$ and $b$ are arbitrary real numbers. Let 
\[
X^{*}_{\epsilon}(t)=(q^{*}_{\epsilon}(t),\nu^{*}_{\epsilon}(t),\theta^{*}_{\epsilon}(t))
\]
denote the solution of the closed-loop model from these initial conditions.

Since the nominal motion is a positive rotation, nearby trajectories
can locally be parameterized by their unwrapped pendulum angle $q$. Define
their arrival-time function $t_{\epsilon}(q)$ by 
\begin{equation}
q_{\epsilon}(t_{\epsilon}(q))=q,\label{eq:q_ep}
\end{equation}
i.e., $t_{\epsilon}(q)$ is the time when $q_{\epsilon}$ reachs $q$,
and we write $t_{*}(q)=t_{0}(q)$. Thus, at a fixed angle $q$, we
compare the nominal state at time $t_{*}(q)$ with the perturbed state
at time $t_{\epsilon}(q)$. These times generally differ.

For any trajectory-dependent quantity $f_{\epsilon}(t)$, denote
\[
\delta_{t}f(t):=\left.\frac{\partial f_{\epsilon}(t)}{\partial\epsilon}\right|_{\epsilon=0},\quad\delta_{q}f(q):=\left.\frac{\partial f_{\epsilon}(t_{\epsilon}(q))}{\partial\epsilon}\right|_{\epsilon=0}.
\]
By definition, $\delta_{t}f$ is a variation at fixed clock time,
while $\delta_{q}f$ a variation at fixed pendulum angle, which is
exactly the quantity we shall work with.

Differentiating \eqref{eq:q_ep} gives 
\[
\delta t(q)=-\frac{\delta_{t}q(t_{*}(q))}{\nu_{*}(t_{*}(q))},
\]
where we omit the subscript since $\delta_{t}t=\delta_{q}t$.

The following technical assumption is instrumental, which helps us reduce the complex 
neural dynamics to a simple behavior model.
\begin{assumption} \label{ass:phase-only}  Assume that near
the nominal entrained orbit, the effect of sensory feedback on the
motor-driving voltage is a temporal advance or delay, to first order
at the next motor-onset threshold crossing. In particular, the phase
attained at the next motor onset after $M_{{\rm on},k}$ is unchanged
to first order
\[
\theta_{\epsilon}(s_{k,\epsilon})=\theta^{*}_{M,k}+o(\varepsilon).
\]

\end{assumption}
\begin{rem}
Assumption \ref{ass:phase-only} says that a sensory feedback advances
or delays the motor-driving voltage waveform without changing its
shape, to first order near the next motor onset.
Fig. 8 of \cite{schmetterling2024neuromorphic} motivates
the phase-shift description. 
\end{rem}

\subsection{Relative timing coordinate}\label{sec:schedule}

For the motor event with nominal HCO phase $\theta^{*}_{M}$, define
the predicted next motor onset time at $t$ as 
\begin{equation}
\widehat{s}_{\epsilon}(t)=t+\frac{\theta^{*}_{M}-\theta_{\epsilon}(t)}{\omega_{H}}.\label{eq:hat s_ke}
\end{equation}
Differentiating this expression gives 
\begin{equation}
\delta_{q}\widehat{s}=\delta t-\frac{\delta_{q}\theta}{\omega_{H}}.\label{eq:delta s_k}
\end{equation}

At the sensory event $\sigma\in\{A,B\}$, set also
\[
\widehat{s}^{-}_{\sigma,\epsilon}=\widehat{s}_{k,\epsilon}(t^{-}_{\sigma,\epsilon}),\quad\widehat{s}^{+}_{\sigma,\epsilon}=\widehat{s}_{k,\epsilon}(t_{\sigma,\epsilon}+w)
\]
where $t_{\sigma,\epsilon}$ is the sensory event timing. Then by
definition of $\Delta_{\sigma}$, we have
\[
\widehat{s}^{+}_{\sigma,\epsilon}=\widehat{s}^{-}_{\sigma,\epsilon}-\frac{\Delta_{\sigma}(\theta^{-}_{\sigma,\epsilon})}{\omega_{H}},
\]and
\[
\delta t_{\sigma}= \left. \frac{dt_{\sigma,\epsilon}}{d\epsilon} \right|_{\epsilon=0},\quad
	\delta\widehat{s}^{\pm}_{\sigma}=\left. \frac{d\widehat{s}^{\pm}_{\sigma,\epsilon}}{d\epsilon} \right|_{\epsilon=0}.
\]

Define
\begin{equation}
\eta(q)=\delta t(q)-\delta_{q}\widehat{s}(q)=\frac{\delta_{q}\theta}{\omega_{H}},\label{eq:eta_q}
\end{equation}
which is the HCO phase variation at the same mechanical angle, expressed
in units of time. It means the difference between the perturbation
of the pendulum's arrival time and the perturbation of the predicted
motor-onset time.

Note that at the sensory event $\sigma \in \{A, B\}$, we have
\[
\eta^{-}_{\sigma}=\delta t_{\sigma}-\delta\widehat{s}^{-}_{\sigma},\quad\eta^{+}_{\sigma}=\delta t_{\sigma}-\delta\widehat{s}^{+}_{\delta}.
\]
Equations \eqref{eq:hat s_ke} - \eqref{eq:eta_q} apply outside the
sensory-response intervals.

\subsection{The transverse coordinate}
In this subsection, we are in a position to introduce the transverse coordinates around a given entrained
periodic orbit. We shall use variation of the energy and the relative timing that we introduced in the
previous subsection.

At $q$, the mechanical energy is 
\begin{equation}
E(q,\nu)=\frac{1}{2}M\nu^{2}+V(q).\label{eq:nonlinear-energy}
\end{equation}
Define its fixed-angle variation at $q$ by $e(q)=\delta_{q}E$. Because
$q$ is held fixed, we have
\begin{equation}
e=M\nu_{*}\delta_{q}\nu\label{eq:e_coord}
\end{equation}
where $\delta_{q}\nu$ is evaluated at $\nu_{*}$. Remember that nominal
quantities indexed by $q$ are evaluated at $t_{*}(q)$. 

We may now use $[e,\eta]^{\top}$ as the transverse coordinate. However,
for reasons that will be clear later, we instead introduce the following
slightly different coordinate
\begin{equation}
\widetilde{e}(q)=e(q)-u^{*}_{M}(q)\nu_{*}(q)\eta(q),\quad z(q)=\begin{bmatrix}\widetilde{e}(q)\\
\eta(q)
\end{bmatrix}.\label{eq:z-coord}
\end{equation}
It is easy to check that 
\begin{align*}
\begin{bmatrix}\widetilde{e}\\
\eta
\end{bmatrix} & =\begin{bmatrix}M\nu_{*} & -u^{*}_{M}\nu_{*}/\omega_{H}\\
0 & 1/\omega_{H}
\end{bmatrix}\begin{bmatrix}\delta_{q}\nu\\
\delta_{q}\theta
\end{bmatrix}.
\end{align*}
We see that the mapping $[\delta_{q}\nu,\,\delta_{q}\theta]^{\top}\mapsto[\widetilde{e},\,\eta]^{\top}$
is invertible since $\nu_*>0$. Hence $z$ is an equivalent coordinate to $[\delta_q \nu, \delta_q \theta]^\top$,
which we work with from now on. 

Although the variations have been defined at fixed angle, their differential
equations may be parameterized by nominal time
\[
z(t)=z(q^{*}(t)).
\]
Accordingly, a dot in the subsequent transverse equations means differentiation
along the nominal trajectory. 

\section{Linearized transverse dynamics}
\subsection{Jumping at the sensory event and motor actuation}
The dynamics of $z(t)$ may experience a jumping at the sensory events and motor actuation,
which we analyze in detail in this subsection.

\subsubsection{Sensory event-edge}
Recall that at the initial $B$ sensory section, all trajectories
have $t_{\epsilon}(0)=0$. Therefore,
\[
\delta t(0)=0,\quad\delta_{q}\nu(0)=a,\quad\delta_{q}\theta(0^{-})=b.
\]
Denote the nominal velocity and HCO phase at the sensory event as
$\nu^{*}_{\sigma}$ and $\theta^{*}_{\sigma}$ respectively. Since
the motor is off, we have $z(0^{-})=[M\nu^{*}_{B}a,\,b/\omega_{H}]^{\top}$. 

By definition of $\widehat{s}_{k,\epsilon}$, we get
\[
\eta^{-}_{\sigma}=\frac{\delta\theta^{-}_{\sigma}}{\omega_{H}},\quad\eta^{+}_{\sigma}-\eta^{-}_{\sigma}=\delta(\widehat{s}^{-}_{\sigma}-\widehat{s}^{+}_{\delta})=\Delta_{\sigma}'\delta\theta^{-}_{\sigma},
\]
which yields
\begin{equation}
\eta^{+}_{\sigma}=h_{\sigma}\eta^{-}_{\sigma},\quad h_{\sigma}=1+\Delta_{\sigma}'(\theta^{*-}_{\sigma}).\label{eq:eta+ eta-}
\end{equation}
Since the sensory input does not act directly on the pendulum, we
have
\begin{equation}
e^{+}_{\sigma}=e^{-}_{\sigma}.\label{eq:e + -}
\end{equation}
Putting \eqref{eq:eta+ eta-} and \eqref{eq:e + -} together yields
the following jumping at the sensory event,
\begin{equation}
z^{+}=J_{\sigma}z^{-},\quad J_{\sigma}={\rm diag}(1,h_{\sigma}),\label{eq:sensory-matrix}
\end{equation}
for $\sigma\in\{A,B\}$. 

\subsubsection{Motor-edge}
The behavior at the motor edge is much simpler, thanks to the coordinate transform from $[e, \eta]^\top$ to
$[\widetilde{e}, \eta]^\top $. We have the following lemma.
\begin{lem}
\label{lem:motor-edge}Suppose Assumptions \ref{ass:nonlinear-orbit}
and \ref{ass:phase-only} hold. Then, at each motor edge \footnote{Here we have omitted the subscript $j$.}
$z^{+}=z^{-}$, in which the superscripts $+$ and $-$ denote the
one-sided variational values associated with the post-switch and pre-switch
flows, evaluated at the nominal switching angle.
\end{lem}

The proof of the lemma is included in Appendix.

\subsection{The linearized transverse system}

Lemma \ref{lem:motor-edge} says that there is no jump at the motor
sensory event under the chosen coordinate $z$. Therefore, the state
transition for $z(t)$ can be depicted as the following sequence 
\begin{equation}
M_{{\rm off}}\xrightarrow[\tau_{1}]{F_{1}}S^{-}_{B}\xrightarrow[0]{J_{B}}S^{+}_{B}\xrightarrow[\tau_{2}]{F_{2}}S^{-}_{A}\xrightarrow[0]{J_{A}}S^{+}_{A}\xrightarrow[\tau_{3}]{F_{3}}M_{{\rm on}}\xrightarrow[d]{P_{d}}M_{{\rm off}}.\label{eq:seq}
\end{equation}
In this sequence, $J_{\sigma}$ means jumps at the sensory event,
and $F_{i}$, $P_{d}$ the smooth state transitions. 

Under Assumption \ref{ass:nonlinear-orbit}, the linearized transverse state
$z=(\widetilde{e},\eta)^{\top}$ satisfies
\begin{equation} \label{eq:transverse}
\dot{z}=A_{{\rm tr}}(t)z
\end{equation} between sensory updates and motor edges,
where
\begin{equation} \label{eq:A_tr}
A_{\mathrm{tr}}(t)=\begin{bmatrix}-\dfrac{D}{M}+\dfrac{u_{M}}{M\nu_{*}(t)} & \dfrac{u_{M}V'(q_{*}(t))}{M}\\
-\dfrac{1}{M\nu_{*}(t)^{2}} & -\dfrac{u_{M}}{M\nu_{*}(t)}
\end{bmatrix}.
\end{equation}
and 
\begin{align*}
	& z^{+}=J_{\sigma}z^{-}  \text{ at an effective sensory update }S_{\sigma}, \\
	&  z^{+}=z^{-}  \text{ at motor edges.} 
\end{align*}
$J_\sigma$ has already been computed as \eqref{eq:sensory-matrix}. The matrix \eqref{eq:A_tr} is computed in
Appendix, Section \ref{subsec:A_tr}. 

With $A_{{\rm tr}}(t)$ at hand, we are ready to compute the state
transition matrices $F_{i}$ and $P_{d}$.

Referring to the event sequence \eqref{eq:seq}, on the free intervals
$i$, $u_{M}=0$, and \eqref{eq:transverse} integrates to 
\begin{equation}
F_{i}=\begin{bmatrix}r_{i} & 0\\
-g_{i} & 1
\end{bmatrix},\label{eq:free-transitions}
\end{equation}
where 
\[
r_{i}=e^{-D\tau_{i}/M},\quad g_{i}=\int^{\tau_{i}}_{0}\frac{e^{-Ds/M}}{M\nu_{i,*}(s)^{2}}ds,
\]
and $\nu_{*,i}$ is the nominal velocity on that interval.

Let $P_{d}=(p_{ij})$ be the complete motor-on transition matrix,
obtained from 
\begin{equation}
\dot{\Psi}=A_{\mathrm{tr}}\Psi,\quad\Psi(0)=I,\quad P_{d}=\Psi(d),\label{eq:motor-transition}
\end{equation}
with $u_{M}=U$ along the nominal motor segment.

For the stability calculation, combine the non-motor factors as 
\begin{equation}
N=F_{3}J_{A}F_{2}J_{B}F_{1}=\begin{bmatrix}r & 0\\
-G & h_{A}h_{B}
\end{bmatrix},\label{eq:nonmotor-product}
\end{equation}
where 
\begin{align}
r=e^{-D(T-d)/M},\quad G=hg_{1}+h_{A}r_{1}g_{2}+r_{1}r_{2}g_{3}.\label{eq:rG}
\end{align}
Thus the full state transition matrix of a complete loop reads
\begin{equation}
\Theta=P_{d}N=\begin{bmatrix}rp_{11}-Gp_{12} & h_{A}h_{B}p_{12}\\
rp_{21}-Gp_{22} & h_{A}h_{B}p_{22}
\end{bmatrix}.\label{eq:Theta}
\end{equation}

\section{Main result}

\subsection{Exact local criterion}

Let $h=h_{A}h_{B}$, see \eqref{eq:eta+ eta-}. We have the following result.
\begin{thm}
\label{thm:nonlinear-exact} Under Assumptions~\ref{ass:nonlinear-orbit}
and \ref{ass:phase-only}, define 
\begin{equation}
\alpha=rp_{11}+hp_{22}-Gp_{12},\quad\beta=e^{-DT/M}h.\label{eq:trace-determinant}
\end{equation}
The periodic rotation $\Gamma_{*}$ is locally exponentially orbitally
stable \emph{if and only if} 
\begin{equation}
\beta<1,\quad|\alpha|<1+\beta.\label{eq:nonlinear-exact-entries}
\end{equation}
\end{thm}
\begin{proof}
The proof relies on Lemma \ref{lem:jury} below. The trace and determinant
of the matrix \eqref{eq:Theta} are
\begin{align*}
{\rm tr}\Theta & =rp_{11}-Gp_{12}+h_{A}h_{B}p_{22},\quad\det\Theta=\det P_{d}\det N.
\end{align*}
By \eqref{eq:nonmotor-product}, $\det N=rh_{A}h_{B}$. For $\det P_{d}$,
note that ${\rm tr}A_{tr}(t)=-D/M$ for all $t$. Hence by Liouville's
formula, $\det P_{d}=e^{-Dd/M}$. As a result,
\[
\det\Theta=rh_{A}h_{B}e^{-Dd/M}=he^{-DT/M}.
\]

By Lemma \ref{lem:jury} below, the matrix $\Theta$ is Schur stable
if and only if \eqref{eq:nonlinear-exact-entries} holds. Under the
stated $C^{1}$ return-map regularity, this Schur condition is equivalent
to local exponential stability of the Poincaré fixed point. This completes the proof.
\end{proof}
\begin{lem}[\cite{jury1962simplified}]
\label{lem:jury}Let $M\in\mathbb{R}^{2\times2}$, and set $a={\rm tr}M$
and $b=\det M$. Then $\rho(M)<1$ if and only if 
\begin{align*}
1-b & >0,\\
1-a+b & >0,\\
1+a+b & >0.
\end{align*}
\end{lem}

The criterion in Theorem \ref{thm:nonlinear-exact} is exact for the
specified regular orbit and retains the complete finite motor pulse.
Its evaluation requires that orbit, the free-flight integrals $g_{i}$,
and $P_{d}$. It is worth pointing out that none of these conclusions
supplies an orbit-existence theorem or an explicit region of attraction.

\subsection{A sufficient condition}
\begin{prop}
\label{prop:nonlinear-sufficient} In addition to Assumptions~\ref{ass:nonlinear-orbit}
and \ref{ass:phase-only}, suppose that there exist some positive
constants $\underline{\nu}$, $K$, $\bar{h}_{A}$, $\bar{h}_{B}$
such that
\begin{equation}
\nu_{*}(t)\ge\underline{\nu},\;|V'(q_{*}(t))|<K\label{eq:operating-bounds}
\end{equation}
for all $t\in[0,T]$ and 
\begin{equation}
0\le h_{A}\le\bar{h}_{A}\le1,\;0\le h_{B}\le\bar{h}_{B}\le1,\;\bar{h}:=\bar{h}_{A}\bar{h}_{B}<1.\label{eq:slope-bounds}
\end{equation}
Let 
\begin{align}
\bar{r} & =\exp\left[-\frac{D}{M}(T-d)\right],\label{eq:rbar}\\
L & =\frac{1}{M}\max\left\{ \frac{3D}{2}+\frac{U}{\underline{\nu}},\,\frac{U}{\underline{\nu}}+\frac{2UK}{D\underline{\nu}^{2}}\right\} .\label{eq:Lsufficient}
\end{align}
If 
\begin{equation}
e^{Ld}\max\left\{ \frac{1+\bar{r}}{2},\bar{h}\right\} <1,\label{eq:nonlinear-sufficient}
\end{equation}
then $\Gamma_{*}$ is locally exponentially orbitally stable.
\end{prop}
\begin{rem}
From \eqref{eq:nonlinear-sufficient}, we see that when $d$ is sufficiently
small so that $e^{Ld}\approx1$, the inequality can be approximated
by
\[
\bar{h}=\bar{h}_{A}\bar{h}_{B}<1
\]
as $\bar{r}<1$. Hence, the accumulated gain of the PRC becomes the
key condition guaranteeing local stability. 
\end{rem}

\begin{rem}
The scalar test avoids computing $P_{d}$ and the $g_{i}$ when bounds
\eqref{eq:operating-bounds} - \eqref{eq:slope-bounds} are available.
Since $e^{Ld}\ge1$, the test requires $\bar{r}<1$ and $\bar{h}<1$,
which are satisfied in view of \eqref{eq:operating-bounds} and \eqref{eq:slope-bounds}.
However, we have seen in Theorem \ref{thm:nonlinear-exact} that $\bar{h}<1$
may not be necessary. 
\end{rem}

\begin{rem}
\label{rem:speed}  We can provide a sufficient condition using system
parameters to ensure that $\nu_{*}(\cdot)$ is lower bounded away
from zero.  For example, it can be shown that
\[
\nu_{\min}\ge\frac{4\pi}{T}-\frac{T(U+2K)}{4M}.
\]
Threfore, to make $\nu_{\min}>0$, it is sufficient that
\begin{equation}
T<\sqrt{\frac{16\pi M}{U+2K}}.\label{eq:T^2}
\end{equation}
We can therefore replace the first condition in \eqref{eq:operating-bounds}
by the more explicit one \eqref{eq:T^2}.
\end{rem}

\subsection{Numerical illustration}

\label{sec:nonlinear-numerical-example}

We illustrate Theorem~\ref{thm:nonlinear-exact} with a dimensionless
example and examine finite perturbations of its periodic rotation.
Take $V(q)=1-\cos q$, and the parameters as follows
\begin{align*}
  & M  =1, \;D=0.15, \; U=12.48,\\
  & d=0.15, \; w=0.02, \; \omega_{H}=\frac{\pi}{2}.
\end{align*}
They define an illustrative reduced phase model and are not fitted
to experimental measurements. The times measured from $B$ sensory
event: $t_{A}=2.16$, $s=2.63$ (the motor onset), $t_{B,{\rm next}}=4$. 

\begin{figure}[h]
\centering
\centering \includegraphics[scale=0.33]{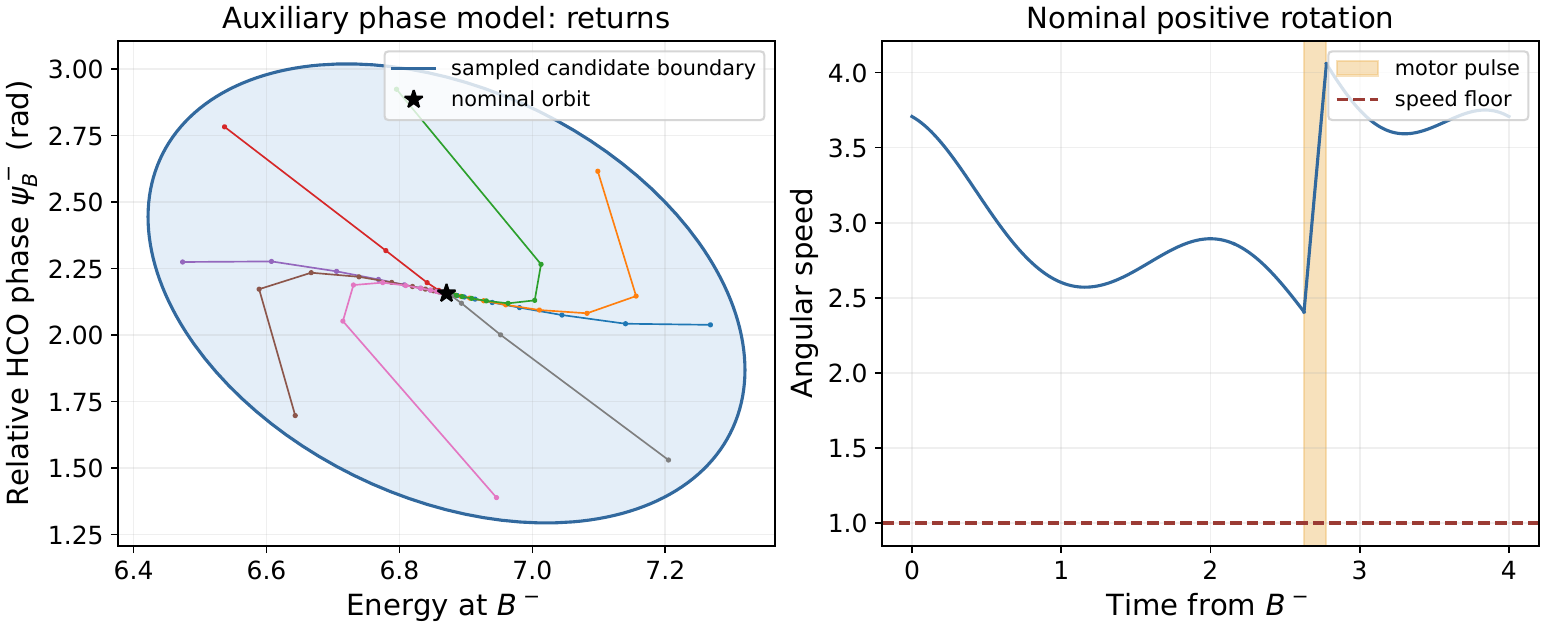}
\caption{Left: returns to the $B^{-}$ section, displayed in energy and HCO
phase. The star is the reference fixed point and the blue ellipse
is a region of attraction.  Right: reference angular speed over one
cycle, with the motor pulse shaded.}\label{fig:example-attraction-region}
\end{figure}

To specify the controller for finite perturbations, motor onset is
a forward passage through the fixed threshold $\theta=\theta^{*}_{M}\pmod{2\pi}$.
Outside sensory responses, $\dot{\theta}=\omega_{H}$. The PRCs are
$\Delta_{\sigma}(\vartheta)=-\tfrac{1}{2}\sin(\vartheta-\phi_{\sigma}),$
with $\phi_{A}=5.5$, $\phi_{B}=2.2$. The centers $\phi_{\sigma}$
remain fixed under perturbations.  On the arrival windows defined
by $|\vartheta-\theta^{*}_{M}-\phi_{\sigma}|\le\pi/3$, the PRCs satisfy
\begin{equation}
\tfrac{1}{2}\le H_{\sigma}'(\vartheta)\le\tfrac{3}{4},\qquad|\Delta_{\sigma}''(\vartheta)|\le\tfrac{1}{2}.\label{eq:example-prc-bounds}
\end{equation}
In particular, $h_{A}=h_{B}=1/2$ on the nominal orbit, and we can
choose $\bar{h}_{A}\bar{h}_{B}=9/16$.

Under these settings, we find
\begin{equation}
\alpha\approx0.85,\quad\beta\approx0.14.\label{eq:example-alpha-beta}
\end{equation}
Hence $\beta<1$ and $|\alpha|\approx0.85<1+\beta\approx1.14$. Thus
the conditions in Theorem~\ref{thm:nonlinear-exact} are satisfied,
and hence the orbit is locally exponentially stable.  In Fig. \ref{fig:example-attraction-region},
we dipict the region of attraction of the periodic orbit on the $B^{-}$
section.

\section{Conclusion}
We obtained 
necessary and sufficient conditions for local orbital exponential stability of a neuromorphic controlled pendulum. 
The analysis is made possible by choosing relative timing and energy as coordinates.
We can see that, even this 1DOF mechanical system requires a delicate analysis once the interaction between event timings and
physical motion is taken into consideration.
The complexity of this analysis is not surprising: the study of limit cycles is known to be challenging in the trajectory space, particularly for high-dimensional systems, and accounting for interactions between events further increase this difficulty. This observation raises a more fundamental question: whether neuromorphic control loops call for a different modeling perspective, one that explicitly accounts for the nature of these interactions.
The framework recently introduced in~\cite{cecconi2026eventbased} offers a promising direction in this respect, as it characterizes each system solely through the input-output relation between events. Although this representation deliberately discards information about the continuous state evolution, it retains the timing information that governs the closed-loop rhythm, regardless of the dimension of the underlying dynamics. Moreover, it provides a modular description of the closed loop, since each subsystem can be characterized in isolation, potentially directly from experimental data, as illustrated here by the phase response curves. Importantly, this perspective is not restricted to oscillatory systems and can also accommodate non-oscillatory excitable systems, as demonstrated in~\cite{wroblowski2026neuromorphic}.

\section{Appendix}
\subsection{Proof of Lemma \ref{lem:motor-edge}}
For clarity, use $j\in\{{\rm on},{\rm off}\}$
to identify an edge of this motor pulse. Its actual time is
\[
t_{{\rm on},\epsilon}=s_{k,\epsilon},\quad t_{{\rm off},\epsilon}=s_{k,\epsilon}+d.
\]
Define the pendulum angle at the edge by
\[
Q_{j,\epsilon}=q_{\epsilon}(t_{j,\epsilon}).
\]
Let 
\[
Q^{*}_{j}=Q_{j,0},\quad\nu_{j}=\nu_{*}(t^{*}_{j})>0,\quad\delta 
Q_{j}= \left. \frac{dQ_{j,\epsilon}}{d\epsilon}\right|_{\epsilon=0}.
\]
Here $\delta Q_{j}$ is the change in the angle where the motor switches.
It is not a variation of position at a fixed angle. Also write
\[
\Delta u_{j}=u^{+}_{M}-u^{-}_{M},
\]
so that $\Delta u_{{\rm on}}=U$ and $\Delta u_{{\rm off}}=-U$. 
(1) First, we show $\eta^{+}=\eta^{-}$. The arrival-time function is continuous
across the edge. Moreover, $dt/dQ=1/\nu$ has the same value on both
sides because the physical velocity does not jump. Differentiating
the matching relation for the arrival-time functions therefore gives
\[
\delta t^{+}_{j}=\delta t^{-}_{j}.
\]
The finalized schedule also has the same variation on both sides.
Hence
\[
\eta^{+}_{j}=\eta^{-}_{j}.
\]
This completes the proof.

(2) First, we show that $\delta Q=-\nu\eta$. By definition, $t_{\epsilon}(Q_{j,\epsilon})=t_{j,\epsilon}$.
Differentiating this gives
\[
\delta t(Q^{*}_{j})+\frac{dt_{*}}{dQ}(Q^{*}_{j})\delta Q_{j}=\delta t_{j}.
\]
Since $dt_{*}/dQ=1/\nu_{*}$, and $\delta t_{j}=\delta\widehat{s}_{k}$
at both edges, we get
\[
\delta Q_{j}=-\nu_{j}(\delta t(Q^{*}_{j})-\delta\widehat{s}_{k})=-\nu_{j}\eta_{j}.
\]

Finally we show $\widetilde{e}^{+}=\widetilde{e}^{-}$. It sufficies
to show
\[
e^{+}=e^{-}+\nu\eta\Delta u.
\]
From the system \eqref{eq:common-plant}, we have
\[
\dot{E}=\nu(u_{M}-D\nu).
\]
Since $\nu>0$,
\begin{equation}
\frac{dE}{dq}=u_{M}-D\nu.\label{eq:dE/dq}
\end{equation}
Position and velocity remains continuous at a motor edge, so the physical
energy satisfies
\begin{equation}
E^{-}_{\epsilon}(Q_{j,\epsilon})=E^{+}_{\epsilon}(Q_{j,\epsilon}).\label{eq:energy-same}
\end{equation}
Differentiating the above expression yields
\[
e^{-}_{j}+ \left. \frac{dE^{-}_{*}}{dQ}\right|_{Q^{*}_{j}}\delta Q_{j} 
	= e^{+}_{j}+ \left. \frac{dE^{+}_{*}}{dQ}\right|_{Q^{*}_{j}}\delta Q_{j}.
\]
Using \eqref{eq:dE/dq}, 
\[
e^{-}_{j}+(u^{-}_{M}-D\nu_{j})\delta Q_{j}=e^{+}_{j}+(u^{+}_{M}-D\nu_{j})\delta Q_{j},
\]
from which we deduce 
\[
e^{+}_{j}-e^{-}_{j}=-\Delta u_{j}\delta Q_{j}=\nu_{j}\eta_{j}\Delta u_{j},
\]
as desired. 

\subsection{Computation of $A_{\rm tr}$} \label{subsec:A_tr}
On a smooth interval with fixed motor mode and no sensory schedule
update, we have
\[
\frac{de}{dq}=\frac{d\delta_{q}E}{dq}=-D\delta_{q}\nu
\]
where we have used \eqref{eq:dE/dq}. Thus
\begin{equation}
\label{eq:de/dt}
	\begin{aligned}
		\frac{de(q_{*}(t))}{dt} & =\nu_{*}(t)\frac{de}{dq} \\
					& =-D\nu_{*}\delta_{q}\nu \\
					& =-\frac{D}{M}e(q_{*}(t)),
	\end{aligned}
\end{equation}
in which we invoked $\delta_{q}\nu=e/(M\nu_{*})$. Similarly, 
\begin{align}
\frac{d\eta}{dq} & =\frac{d}{dq}(\delta t(q)-\delta_{q}\widehat{s}),\label{eq:d=00005Ceta/dq}
\end{align}
and
\begin{equation}
	\begin{aligned}
		\frac{d\widehat{s}_{\epsilon}(t_{\epsilon}(q))}{dq} 
		& =\frac{dt_{\epsilon}(q)}{dq}-\frac{1}{\omega_{H}}
			\dot{\theta}_{\epsilon}(t_{\epsilon}(q))\frac{dt_{\epsilon}}{dq} \\
		& =\frac{dt_{\epsilon}(q)}{dq}-\frac{1}{\omega_{H}}
			\omega_H \frac{dt_{\epsilon}}{dq} \\ 
		& =0.\label{eq:ds_e/dq}
\end{aligned}
\end{equation}
From \eqref{eq:q_ep}, we get
\begin{equation}
\dot{q}_{\epsilon}(t_{\epsilon}(q))\frac{dt_{\epsilon}}{dq}=1\implies\frac{dt_{\epsilon}}{dq}=\frac{1}{\nu_{\epsilon}(t_{\epsilon}(q))}.\label{eq:dt_e/dq}
\end{equation}
Combining \eqref{eq:d=00005Ceta/dq} - \eqref{eq:dt_e/dq} yields
\begin{equation}\label{eq:d eta/dt}
\begin{aligned}
\frac{d\eta(q_{*}(t))}{dt} & =\nu_{*}\frac{d\eta}{dq} \\
			   & =\nu_{*}\frac{d}{dq}(\delta t(q)-\delta_{q}\widehat{s})\\
 & =\nu_{*}\delta_{q}\left(\frac{1}{\nu}\right)\\
 & =-\frac{e}{M\nu^{2}_{*}}.
\end{aligned}
\end{equation}

Since $u_{M}$ is constant on these intervals, transforming \eqref{eq:de/dt}
and \eqref{eq:d eta/dt} into the $z$ coordinate gives \eqref{eq:A_tr}.

\subsection{Proof of Proposition \ref{prop:nonlinear-sufficient}}
Set $Q_{0}=D\underline{\nu}^{2}$ and 
\[
S=\begin{bmatrix}1/Q_{0} & 0\\
0 & 1/2
\end{bmatrix}.
\]
Equation~\eqref{eq:free-transitions} gives $Q_{0}g_{i}\le1-r_{i}$.
Since each term in $G$ (see \eqref{eq:rG} is non-negative, we have
\begin{align*}
Q_{0}G & \le h(1-r_{1})+h_{A}r_{1}(1-r_{2})+r_{1}r_{2}(1-r_{3})\\
 & \le1-r_{1}r_{2}r_{3}\\
 & =1-r.
\end{align*}
Consequently 
\begin{align}
SNS^{-1} & =\begin{bmatrix}r & 0\\
-Q_{0}G/2 & h
\end{bmatrix},\label{eq:N-norm}
\end{align}
from which it follows that
\[
\|SNS^{-1}\|_{1}\le\max\left\{ \frac{1+r}{2},h\right\} ,
\]
where $\|\cdot\|_{1}$ represents the matrix $1$-norm. 

During the motor pulse, the first absolute column sum of $SA_{\mathrm{tr}}S^{-1}$
is bounded by $(3D/2+U/\underline{\nu})/M$, and the second by $(U/\underline{\nu}+2UK/(D\underline{\nu}^{2}))/M$.
Hence $\|SP_{d}S^{-1}\|_{1}\le e^{Ld}$, and the spectral radius can be
bounded as follows
\begin{align*}
\rho(\Theta) & =\rho(SP_{d}S^{-1}SNS^{-1}) \\
	     & \le\|SP_{d}S^{-1}SNS^{-1}\|_{1}\\
 & \le e^{Ld}\|SNS^{-1}\|_{1} \\
 & \le e^{Ld}\max\left\{ \frac{1+r}{2},h\right\} \\
 & \le e^{Ld}\max\left\{ \frac{1+\bar{r}}{2},\bar{h}\right\} \\
 & <1.
\end{align*} 
The proof is complete.

\bibliographystyle{IEEEtran}
\bibliography{neuromorphic}

\end{document}